# High-temperature oxidation behavior of neutron-irradiated tungsten in an 80% Ar–20% $O_2$ gas mixture[†]

M. I. Kobayashi[1,2,*], A. Matsumoto[3], L. S. Loftus[4], M. Shimada[4], H. Noto[1,2], M. Tokitani[1,2], E. Morishita[1], T. Otsuka[5], Y. Oya[6], Y. Hatano[3], T. Koyanagi[7]

[1] National Institute for Fusion Science, National Institutes of Natural Sciences, Toki 509-5292, Japan

[2] The Graduate University for Advanced Studies, SOKENDAI, Toki 509-5292, Japan

[3] Graduate School of Engineering, Tohoku University, 6-6-01-2 Aramaki-aza-Aoba, Aoba-ku, Sendai 980-8579, Japan

[4] Fusion Safety Program, Idaho National Laboratory, Idaho Falls, ID 83415 USA

[5] Kindai University, 3-4-1 Kowakae, Higashi-Osaka, Osaka 577-8502, Japan

[6] Shizuoka University, 836 Ohya, Suruga-ku, Shizuoka 422-8529, Japan

[7] Materials Science and Technology Division, Oak Ridge National Laboratory, P.O. Box 2008, Oak Ridge, TN 37831, USA

* Corresponding author. E-mail: kobayashi.makoto@nifs.ac.jp

Abstract:

Pure W samples were irradiated with neutrons at temperatures of 906–1394 K to a dose of 0.44–0.75 dpa. Their oxidation behavior was systematically investigated in a 20% $O_2$/Ar atmosphere at temperatures between 873 and 1173 K using thermogravimetry. Unirradiated W and a W–Re alloy were examined for comparison.

The neutron-irradiated W exhibited weight gain rates comparable to those of the unirradiated W. Both neutron-irradiated and unirradiated samples showed nearly linear weight gains across all tested temperatures. These kinetics support interfacial reaction control.

All three neutron-irradiated W samples had black oxide scales after the final oxidation step at 1173 K, whereas unirradiated W formed a yellow oxide at or above 973 K. The oxide scale on the unirradiated W–Re alloy was black, resembling that of the neutron-irradiated W.

Cracks observed in oxidized Re-free W are consistent with non-protective scale growth associated with the large volume expansion upon oxidation, whereas Re oxidation and volatilization may favor oxygen-deficient W oxides in the alloy. We propose that transmutation-generated Re contributes to the black scale on irradiated W by the formation of oxygen-deficient W oxides.

# 1. Introduction

Because of its high melting point, low sputtering yield, and excellent thermal conductivity, W is widely recognized as a leading candidate plasma-facing material (PFM) for future fusion reactors, including DEMO [1-4]. However, during long-term reactor operation, W is inevitably subjected to intense neutron irradiation, leading to displacement damage and the formation of transmutation products such as Re, Os, and Ta. For example, one representative fusion reactor calculation estimated that, after five years of operation, W would contain approximately 3.8 atom % Re, 1.4 atom % Os, and 0.8 atom % Ta [5,6].

Neutron irradiation can alter the mechanical and physical properties of W through both displacement damage and transmutation. Irradiation-induced vacancies, dislocation loops, and voids can cause hardening, embrittlement, and degradation of thermal conductivity [4]. Furthermore, Re and Os can affect microstructural evolution and phase formation, particularly as their concentrations increase during irradiation. For example, transmutation-generated Re has been reported to modify defect evolution and can promote Re-rich precipitation in W, depending on irradiation temperature, dose, and Re concentration [7,8]. For its effects on ductility and other mechanical properties, Re is studied as an intentional alloying addition to W although these benefits are accompanied by disadvantages such as reduced thermal conductivity and possible formation of brittle phases at high Re concentrations or irradiation doses [4,6].

In addition to their effects on mechanical and physical properties, neutron-induced displacement damage and transmutation products may influence the oxidation behavior of W. This behavior is relevant to fusion reactor safety because plasma-facing components may be exposed to oxygen at elevated temperatures during loss-of-vacuum or air-ingress accidents [9, 10]. Oxidation of W can lead to rapid material degradation, while oxidation of its transmutation products may produce volatile species that can be released from the plasma-facing components.

Displacement damage provides one possible origin of irradiation-induced changes in oxidation behavior. Vacancies, dislocation loops, voids, and associated microstructural heterogeneities may alter the density of reactive sites, oxide nucleation behavior, and transport pathways for oxygen and metal atoms. Transmutation products also provide a possible origin of irradiation-induced changes in oxidation behavior. Moreover, Re can form volatile oxides, such as $Re_2O_7$ [11,12], and Os warrants consideration because $OsO_4$ is highly volatile and acutely toxic [13]. Thus, both Re- and Os-containing species are potentially relevant to the oxidation and release behavior of neutron-irradiated W. In general, direct oxidation data for neutron-irradiated bulk W remain scarce, and the extent to which displacement damage and transmutation products affect its oxidation kinetics and oxide-scale evolution has not yet been established.

To fill the knowledge gaps, the primary objective of the present study is to determine the overall effect of neutron irradiation on the high-temperature oxidation behavior of W. The oxidation behavior of neutron-irradiated W samples with damage levels of 0.44–0.75 dpa was systematically investigated over a wide temperature range (873–1173 K) in a controlled 80% Ar–20% $O_2$ gas mixture using thermogravimetric analysis (TGA) and compared directly with unirradiated W. This comparison reveals the combined influence of irradiation defects and transmutation products on the oxidation kinetics and oxide-scale appearance.

Because the radioactivity of the neutron-irradiated samples restricts the range of applicable post-oxidation characterization techniques, an unirradiated W–Re alloy was also examined as a reference for the effect of Re addition on oxide growth. Re is a major transmutation product in W and is also used as an intentional alloying element. Additionally, previous experimental studies using W–Re alloys showed that adding Re can modify oxide growth and surface morphology [14, 15]. We therefore compared the scale morphology, surface chemistry, and oxide phases on unirradiated W and W–Re to interpret the oxidation behaviors of neutron-irradiated W.

## 2. Experimental

### 2.1. Materials

Two types of samples were prepared: pure W and W–Re alloy containing 10 wt % Re (hereafter denoted as W–10%Re). Both materials were polycrystalline and fabricated by A.L.M.T. Corp. The impurity concentration of pure W is reported to be less than 0.05 atom % [16]. The samples were disk-shaped with a diameter of 6 mm and a thickness of 0.5 mm, and their surfaces were mechanically polished to a mirror finish. After polishing, the samples were heat-treated in a vacuum at 1273 K for 1 h for stress-relief annealing.

### 2.2. Neutron irradiation

Neutron irradiation was carried out for pure W in the High Flux Isotope Reactor (HFIR), a US Department of Energy (DOE) Office of Science user facility at Oak Ridge National Laboratory (ORNL). The W samples were installed in an MFE-RB-19 J capsule (hereafter referred to as RB-19 J capsule) [17,18], which is equipped with a Gd layer that functions as a thermal neutron absorber, thereby enabling predominantly fast neutron irradiation. The fast neutron fluence and irradiation temperature were varied by the position of the sample in the capsule. The samples used in this study (n-irr. W_1, n-irr. W_2, and n-irr. W_3) were irradiated under the conditions summarized in Table 1. The irradiation temperature was estimated using passive SiC thermometry [19,20] in the RB-19 J capsule. Our previous study reported that the Re concentration produced in W samples via transmutation was 0.26 atom % after irradiation in HFIR using the RB-19 J capsule at an irradiation temperature of 864 K and a damage level of 0.35 dpa [21]. Assuming that the Re concentration in the W sample scales proportionally with the damage level, the Re concentration in W samples used in the present study can be estimated to be below 0.6 atom %.

Hereafter, these neutron-irradiated pure W samples are denoted as neutron-irradiated W, and pure W samples without neutron irradiation are denoted as unirradiated W.

## 2.3. Thermogravimetric analysis

The oxidation kinetics of the samples were evaluated by TGA (Shimadzu TG-50) at Idaho National Laboratory. Each sample was heated in a flowing gas mixture of 20% $O_2$ with 80% Ar (20% $O_2$/Ar), at a total flow rate of 70 sccm. The temperature range was 873–1173 K. The irradiated samples received no post-irradiation cleaning. Before oxidation, the samples were held in a pure Ar atmosphere at the respective experiment temperature for more than 30 min to stabilize the baseline of the TGA system and remove adsorbed moisture. Subsequently, the gas atmosphere was switched from pure Ar to 20% $O_2$/Ar, and the mass change was continuously monitored. The weight gain curves were recorded during isothermal oxidation at each temperature for up to 30 min, allowing the weight gain rate to be determined.

After completion of oxidation at a given temperature, the gas atmosphere was switched back to pure Ar, and the furnace was heated to the next target temperature. The sample was held in pure Ar for more than 30 min at this new temperature to stabilize the TGA signal. Subsequently, the atmosphere was changed again to 20% $O_2$/Ar to perform the oxidation test for another 30 min. This sequence was repeated for all temperatures, using the same sample throughout the entire series of measurements.

## 2.4. Surface and structural characterization for unirradiated samples

Separate unirradiated W and W–10%Re samples were oxidized at each temperature (873, 973, 1073, or 1173 K) under 20% $O_2$/Ar for more than 30 min. Then, the surface morphologies, chemical states, and phase compositions were analyzed.

The surface morphologies were examined via scanning electron microscopy (SEM; JEOL JSM-7100F) and a focused ion beam and SEM system (FIB-SEM) nanoDUE’T NB5000 (Hitachi High-Technologies Corp.) at the National Institute for Fusion Science (NIFS) to observe microstructural features such as crack formation, oxide grain growth, and localized swelling.

Chemical states of W, Re, and oxygen were analyzed using X-ray photoelectron spectroscopy (XPS; ULVAC-PHI, GENESIS), at Shizuoka University, equipped with a monochromatic Al-K$\alpha$ source. Before each measurement, the surface was sputter-cleaned with 3 keV $Ar^+$ ions for several minutes to remove adventitious carbon and surface contaminants. The W 4f and Re 4f spectra were recorded.

The phase composition of the oxide scale was characterized by X-ray diffraction (XRD; Rigaku RINT-2200) at NIFS using Cu-K$\alpha$ radiation ($\lambda$ = 1.542 Å) with a $2\theta$ scanning range of 20°–65°.

# 3. Results

Figure 1 shows the time evolution of weight gain for neutron-irradiated W (irradiated at ~1394 K) and unirradiated W at each temperature. For both materials and all oxidation temperatures, the sample weight increased as oxidation progressed. After an initial transient, the mass increased nearly linearly with time.

Figure 2 summarizes the weight gain rates for neutron-irradiated W and unirradiated W obtained as the slopes of the linear weight gain regions as a function of the reciprocal oxidation temperature. The weight gain rates of neutron-irradiated W samples were comparable with the weight gain rate of the unirradiated sample. No clear difference in weight gain rates was observed for neutron-irradiated W samples with various neutron irradiation temperatures and damage levels. The weight gain rate increased exponentially with temperature for all samples, almost following an Arrhenius-type relationship. The apparent activation energy obtained from the successive oxidation steps for unirradiated W was approximately 120 kJ $mol^{-1}$, consistent with previous reports [22,23].

Despite the similarity in the oxidation kinetics, a distinct difference in coloration was observed between neutron-irradiated W and the unirradiated sample after oxidation. Figure 3 displays photographs of the neutron-irradiated W (irradiated at ~1394 K) and unirradiated W after the oxidation in the TGA device at 1173 K. After the final step at 1173 K, unirradiated W had a yellow scale, whereas all three neutron-irradiated samples (n-irr. W_1, W_2, and W_3) had black scales. To examine the role of Re in this color difference, we compared the oxides on unirradiated W and W–10%Re.

The weight gain rates for W–10%Re during oxidation under various temperatures are also shown in Fig. 2, and photographs of unirradiated W and W–10%Re before and after oxidation at different temperatures can be found in Fig. 4. As shown in Fig. 2, the W–10%Re alloy exhibited a lower net weight gain rate than unirradiated W. Volatilization of Re oxides can offset part of the mass gain due to oxidation [11,14]. For example, $Re_2O_7$ melts at about 570 K and boils at about 633 K [12].

The appearances of sample surfaces found in Fig. 4 indicate that both materials showed similar metallic surfaces before oxidation. However, the shape and color after oxidation were clearly different, in particular at higher oxidation temperatures. For unirradiated W, the black oxide layer formed after oxidation at 873 K, whereas the sample turned yellow at 973 K and higher temperatures. Also, the sample volume clearly increased with increasing oxidation temperatures. By contrast, the black oxide formed in W–10%Re even after oxidation at 1173 K, similar to neutron-irradiated W. The increase in sample volume was not significant in W–10%Re compared to unirradiated W.

Figure 5 shows the surface morphology of unirradiated samples after oxidation at 1073 K. For unirradiated W, a network of cracks extended across the surface. For W–10%Re, cracks were not interconnected, and mound-shaped structures with cracks were locally formed on the surface. The surface morphologies of oxidized unirradiated samples observed by SEM with a high magnification are displayed in Fig. 6. For both unirradiated samples, the oxide grains in the oxide scale coarsened with increasing oxidation temperature. Also, the oxide grains in the oxide scale formed on the unirradiated W were closely connected, whereas intergranular voids were observed in the oxide scale of W–10%Re after oxidation at 1173 K.

Figure 7 exhibits the XPS spectra of W 4f and Re 4f electrons for unirradiated W–10%Re before and after oxidation experiments under various temperatures. Peaks at around 31 eV and 33 eV observed in the sample before oxidation can be attributed to the metallic-state W [14]. Also, peaks at around 41 eV and 43 eV are assigned to the metallic-state Re [14]. The peaks for W 4f electrons shifted toward higher binding energy side after oxidation, indicating the oxide formation. By contrast, no clear shift of Re 4f peaks was observed. Instead, the peak area for Re 4f electrons decreased above the oxidation temperature of 1073 K.

The XRD patterns of unirradiated samples before and after oxidation at various temperatures are shown in Fig. 8. For comparison, reference XRD patterns were simulated using VESTA [24] from crystallographic information files obtained from a crystallographic database. Here, the calculated reference patterns correspond to body-centered cubic W (cubic, Im-3m), $WO_2$ (monoclinic, P21/c), $W_{18}O_{49}/WO_{2.72}$ (monoclinic, P2/m), $W_{10}O_{29}/WO_{2.9}$ (monoclinic, P2/m), and the $WO_3$ polymorph used in the database calculation (tetragonal, P-421m) [25-29]. XRD patterns of unirradiated W and W–10%Re before oxidation were clearly similar to each other; two peaks were observed at around 40° and 58°. These peaks were assigned to the metallic W phase, indicating that most of the Re atoms in W–10%Re formed a substitutional solid solution with W. For unirradiated W oxidized at 873 K, diffraction peaks corresponding to $WO_{2.72}$ were observed in addition to the metallic W peaks. The peaks of both W and $WO_{2.72}$ disappeared as the oxidation temperature increased, indicating the growth of oxide scale with progressive oxidation toward higher oxidation states. For W–10%Re, peaks of $WO_{2.72}$ were hardly observed, and the peaks by metallic W phase could be observed even at 973 K. At and above 1073 K, both samples showed similar XRD patterns, and these patterns were almost consistent with the reference XRD patterns of $WO_{2.9}$ and $WO_3$. Because the XRD patterns of $WO_{2.9}$ and $WO_3$ are very similar, the present data do not distinguish these phases.

## 4. Discussion

The TGA measurements conducted under oxidation conditions revealed that the weight gain rates of neutron-irradiated W and unirradiated W were comparable with each other. The oxygen supply (14 sccm, equivalent to about 20 mg min$^{-1}$ at 0 °C and 1 atm) greatly exceeded the mass gain rates measured for pure W. In addition, neutron-irradiated and unirradiated W both exhibited a linear weight gain with time. With increasing oxidation duration, the oxide scale developed and gradually thickened. If the weight gain rate were governed by oxygen diffusion through the oxide scale to the underlying W metal in the bulk, then a thicker oxide scale formed during prolonged oxidation would be expected to retard oxygen transport, resulting in a decrease in the weight gain rate. However, the observation of a linear weight gain over a range of oxidation temperatures strongly suggests that oxygen diffusion through the oxide scale is not the rate-determining process. Instead, the oxidation kinetics are more likely controlled by the chemical reaction at the metal/oxide interface, indicating that the oxide scale does not function as an effective diffusion barrier for oxygen. This behavior can be attributed to the large Pilling–Bedworth ratio of W (~3.3 [6,30]). The substantial volume expansion associated with oxidation is expected to induce extensive crack networks within the oxide scale, as shown in Fig. 5(a). These cracks serve as diffusion pathways, allowing oxygen to readily reach the metal/oxide interface.

Although the rates of mass gain were comparable, irradiated and unirradiated W developed different scale colors at 1173 K (Fig. 3). Unirradiated W–Re alloy reproduced this color difference in the isothermal tests (Fig. 4), suggesting that Re affects the oxide formation at the surface.

It is well known that $WO_2$ and $WO_3$ exhibit coloration of black and yellow, respectively [31,32]. Additionally, the color of oxide scale on W can vary with the formation of nonstoichiometric W oxides. For example, $WO_{2.72}$ and $WO_{2.9}$, which are the oxygen-deficient W oxides, exhibit violet and dark blue color, respectively [6,30]. The yellow color of unirradiated W at the higher oxidation temperatures is consistent with $WO_3$. In W–10%Re, the dark color may indicate oxygen-deficient W oxides. The weak or absent $WO_{2.72}$ peaks in XRD patterns (Fig. 8) can make $WO_{2.9}$ a plausible constituent of the alloy scale. Phase diagrams indicate that $WO_{2.9}$ is stable over a range of oxygen partial pressures at elevated temperatures [6,33]. Its formation in the alloy thus offers a physical explanation for the dark scale.

The mound-shaped structures on the surface of oxidized W–10%Re observed in Fig. 5 may be associated with localized oxidation of Re and volatilization processes occurring heterogeneously across the surface. The weaker Re signal on the surface of oxidized W–10%Re after high-temperature oxidation (Fig. 7) is consistent with Re oxide volatilization, as reported for W–Re alloys by Otsuka et al. [14]. Local loss of volatile Re oxides could also contribute to the intergranular gaps observed at 1173 K (Fig. 6).

Together, the alloy observations suggest that Re oxidation and volatilization may favor oxygen-deficient W oxides. On this basis, we propose that transmutation-generated Re contributes to the black scale formation on irradiated W at 1173 K through a similar process.

## 5. Conclusions

In this study, we investigated the oxidation kinetics and oxide evolution of neutron-irradiated W in comparison with unirradiated W and W–10%Re alloy under 20% $O_2$/Ar at temperatures between 873 and 1173 K. Integrating the results of TGA measurements with XRD, XPS, and SEM analyses yielded the following conclusions:

- The measured weight gain rates were comparable for neutron-irradiated W and unirradiated W under the present irradiation conditions.
- Linear oxidation kinetics were observed for both neutron-irradiated and unirradiated W samples, supporting interfacial reaction control.
- Despite the similarity in the oxidation kinetics, the surface coloration differed markedly: unirradiated W formed a yellow scale at high temperatures, whereas both neutron-irradiated W and unirradiated W–10%Re retained a dark oxide layer. In W–10%Re, the weaker near-surface Re signal is consistent with Re oxide volatilization, and the dark color and XRD pattern are compatible with oxygen-deficient W oxides such as $WO_{2.9}$.

Under the conditions studied, neutron irradiation changed the appearance of the oxide scale while the rates of mass gain remained comparable. The comparison with W–10%Re suggests that transmutation-generated Re contributes to the black scale on irradiated W by favoring oxygen-deficient W oxides.

## Acknowledgments

This work was performed under the framework of Japan-US Research Collaboration FRONTIER Project and used resources at HFIR, a DOE Office of Science user facility operated by ORNL. The ORNL research was sponsored by the DOE Office of Fusion Energy Sciences, under contract DE-AC05-00OR22725 with UT-Battelle, LLC. This work was also conducted at Idaho National Laboratory sponsored by the DOE Office of Science, Office of Fusion Energy Sciences, under the DOE Idaho Operations Office contract number DE-AC07-05ID14517 and under the UT-Battelle, LLC contract DE-AC05-00OR22725. This research was also supported by Japan’s National Institutes of Natural Sciences research program number 01412302. The authors acknowledge Lauren M. Garrison, Josina W. Geringer, and Yutai Katoh at ORNL for managing the neutron irradiation experiments. The authors wish to thank Erica Heinrich at ORNL for reviewing and editing this manuscript.

This work was performed with the support and under the auspices of the NIFS Collaboration Research program (NIFS25KSPU003).

References

[1] Y. Ueda et al., “Baseline high heat flux and plasma facing materials for fusion”, Nucl. Fusion, 57 (2017) 092006.

[2] C. Luo et al., “Research status of tungsten-based plasma-facing materials: A review”, Fusion Eng. Design, 190 (2023) 113487.

[3] R. Alba et al., “Materials to Be Used in Future Magnetic Confinement Fusion Reactors: A Review”, Materials, 15 (2022) 6591.

[4] M. Rieth et al., “Behavior of tungsten under irradiation and plasma interaction”, J. Nucl. Mater., 519 (2019) 334-368.

[5] M. R. Gilbert and J.-C. Sublet “Neutron-induced transmutation effects in W and W-alloys in a fusion environment”, Nucl. Fusion, 51 (2011) 043005.

[6] R.G. Abernethy, “Predicting the performance of tungsten in a fusion environment: A literature review”, Materials Science and Technology, 33 (2017) 388-399.

[7] T. Koyanagi et al., “Microstructural evolution of pure tungsten neutron irradiated with a mixed energy spectrum”, J. Nucl. Mater., 490 (2017) 66–74.

[8] A. Hasegawa, M. Fukuda, K. Yabuuchi, and S. Nogami, “Neutron irradiation effects on the microstructural development of tungsten and tungsten alloys,” J. Nucl. Mater. 471 (2016) 175-183.

[9] J. Raeder et al., “Review of the safety concept for fusion reactor concepts and transferability of the nuclear fission regulation to potential fusion power plants”, GRS-389, 2016.

[10] B. Zhou et al., “Preliminary accident analyses of in-vessel LOCA for the CFETR”, Fusion Eng. Design, 203 (2024) 114450.

[11] W. L. Phillips, “The rate of oxidation of rhenium at elevated temperatures in air”, J. Less Common Metals, 5 (1963) 97-100.

[12] D. R. Lide (ed.), CRC Handbook of Chemistry and Physics, 84th ed., CRC Press, Boca Raton, FL, 2003, “Physical Constants of Inorganic Compounds”, entry for rhenium(VII) oxide.

[13] U.S. EPA. Osmium Tetroxide Interim AEGL Document. 2008

[14] T. Otsuka et al., “Effects of rhenium contents on oxidation behaviors of tungsten-rhenium alloys in the oxygen gas atmosphere at 873 K”, Nucl. Mater. Energy, 25 (2020) 100791.

[15] B. Pang et al., “Study on the high-temperature oxidation behavior of W-Re alloys in nuclear fusion”, J. Mater. Sci., 60 (2025) 13621-13635.

[16] Y. Hatano et al., “Deuterium trapping at defects created with neutron and ion irradiations in tungsten”, Nucl. Fusion 53 (2013) 073006.

[17] L. M. Garrison et al., “PHENIX U.S.-Japan Collaboration Investigation of Thermal and Mechanical Properties of Thermal Neutron-Shielded Irradiated Tungsten”, Fusion Sci. Technol., 75 (2019) 499-509.

[18] M. Akiyoshi et al., “Thermal diffusivity of irradiated tungsten and tungsten-rhenium alloys”, J. Nucl. Mater., 543 (2021) 152594.

[19] A. A. Campbell et al., “Method for analyzing passive silicon carbide thermometry with a continuous dilatometer to determine irradiation temperature”, Nucl. Instrum. Methods Phys. Res. B, 370 (2016) 49-58.

[20] H. Wang et al., “Determination of neutron irradiation temperatures of SiC using electrical resistivity method”, J. Nucl. Mater., 540 (2020) 152370.

[21] Y. Nobuta et al., “Effect of rhenium addition on deuterium retention in neutron-irradiated tungsten”, J. Nucl. Mater., 566 (2022) 153774.

[22] D. Nagy and S. A. Humphry-Baker, “An oxidation mechanism map for tungsten”, Scripta Materialia, 209 (2022) 114373.

[23] R. Li et al., “Understanding the oxidation of pure tungsten in air and its impact on the lifecycle of a fusion power plant”, Nucl. Mater. Energy, 45 (2025) 101988.

[24] K. Momma and F. Izumi, “VESTA3 for three-dimensional visualization of crystal, volumetric and morphology data”, J. Appl. Crystallogr., 44 (2011) 1272-1276.

[25] The Materials Project, https://next-gen.materialsproject.org/materials/mp-91?chemsys=W.

[26] Crystallography Open Database, https://www.crystallography.net/cod/1548686.html.

[27] Crystallography Open Database, https://www.crystallography.net/cod/1001678.html.

[28] The Materials Project, https://next-gen.materialsproject.org/materials/mp-27732?formula=W10O29.

[29] The Materials Project, https://next-gen.materialsproject.org/materials/mp-1172828?_skip=15&formula=WO3.

[30] S. Zhou et al., “The frontier of tungsten oxide nanostructures in electronic applications”, iScience, 27 (2024) 109535.

[31] M. Weil and W.-D. Schubert, “The Beautiful Colors of Tungsten Oxides”, Tungsten Newsletter, International Tungsten Industry Association, June 2013.

[32] R. Tilley, Color and Optical Properties of Materials, John Wiley, London, 2000.

[33] C. C. Mardare and A. W. Hassel, “Review on the Versatility of Tungsten Oxide Coatings”, Phys. Status Solidi A, 216 (2019) 1900047.

Table 1 Neutron irradiation conditions of W samples used in this study

| Sample name | Fast neutron flux [$n/cm^2/s$] | Fast neutron Fluence [$n/cm^2$] | Estimated damage [dpa] | Estimated Temp. [K] |
| --- | --- | --- | --- | --- |
| n-irr. W_1 | $4.07 \times 10^{14}$ | $3.31 \times 10^{21}$ | 0.65 | 1394 |
| n-irr. W_2 | $4.62 \times 10^{14}$ | $3.75 \times 10^{21}$ | 0.75 | 1109 |
| n-irr. W_3 | $2.70 \times 10^{14}$ | $2.19 \times 10^{21}$ | 0.44 | 906 |

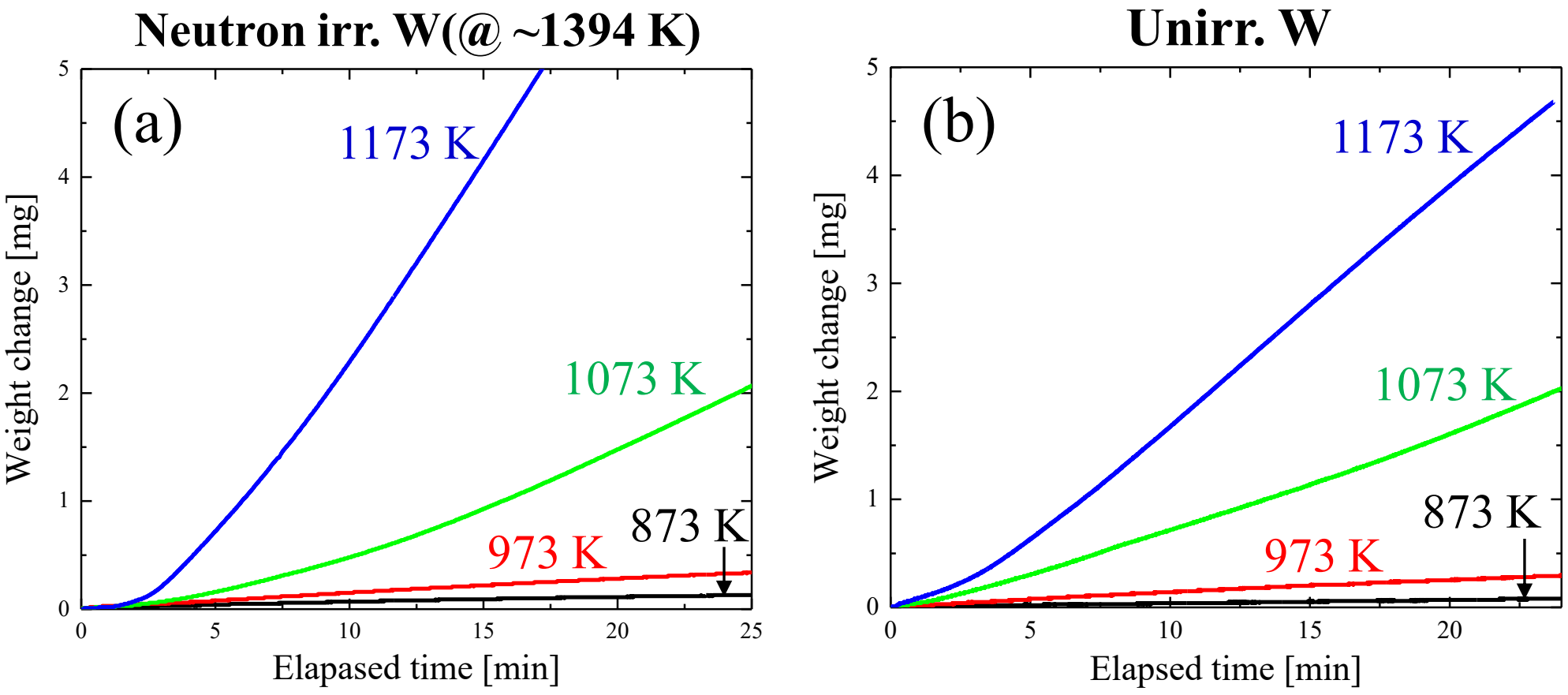

Figure 1 The weight change behaviors of (a) neutron-irradiated W (n-irr. W_1) and (b) unirradiated W during oxidation in thermogravimetric analysis measurement at various temperatures.

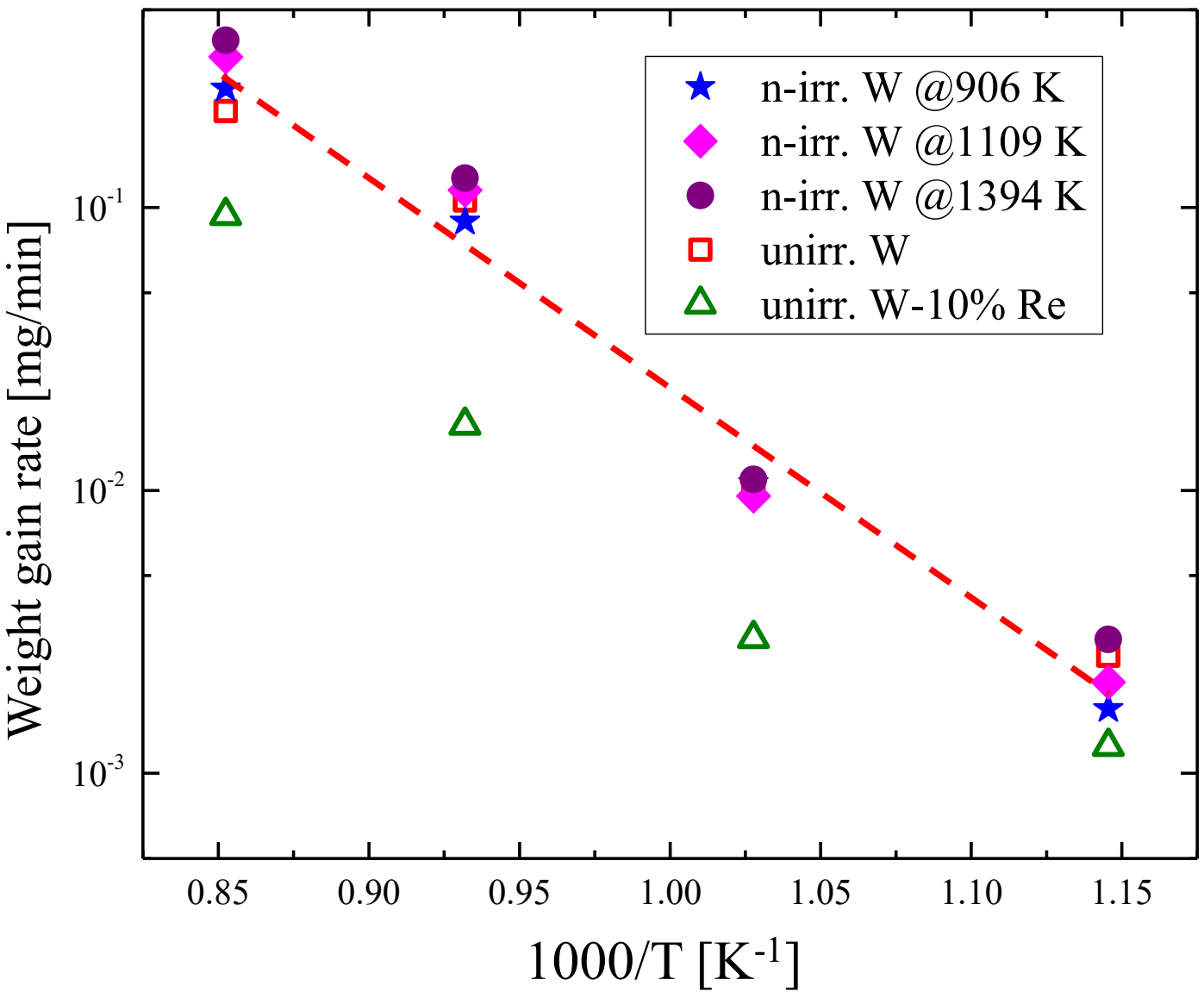

Figure 2 Weight gain rates during oxidation for all examined samples as a function of reciprocal temperature. The red dashed line indicates the fitting curve based on Arrhenius equation for unirradiated W.

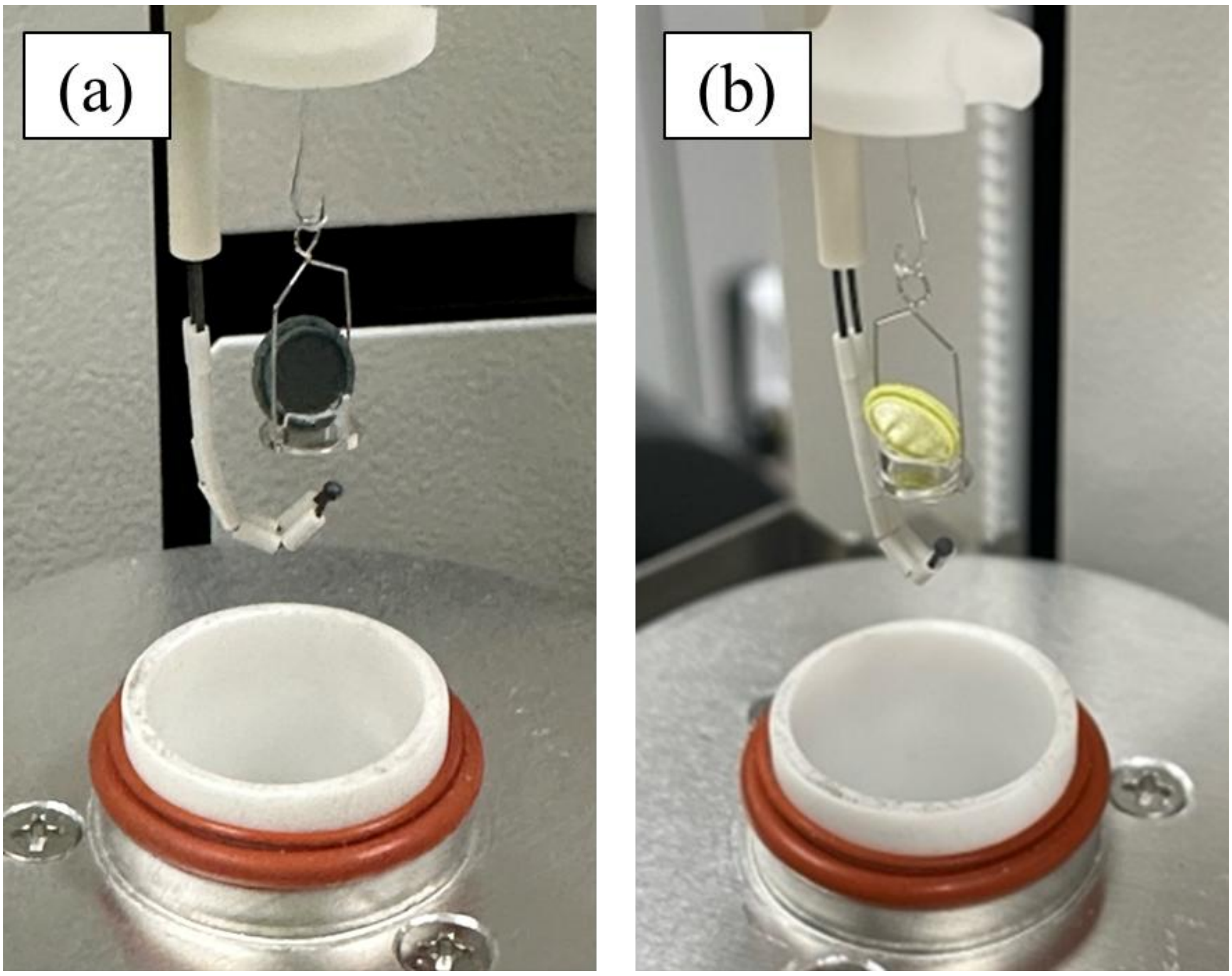

Figure 3 Surface appearance of (a) neutron-irradiated W (n-irr. W_1) and (b) unirradiated W after oxidation at 1173 K.

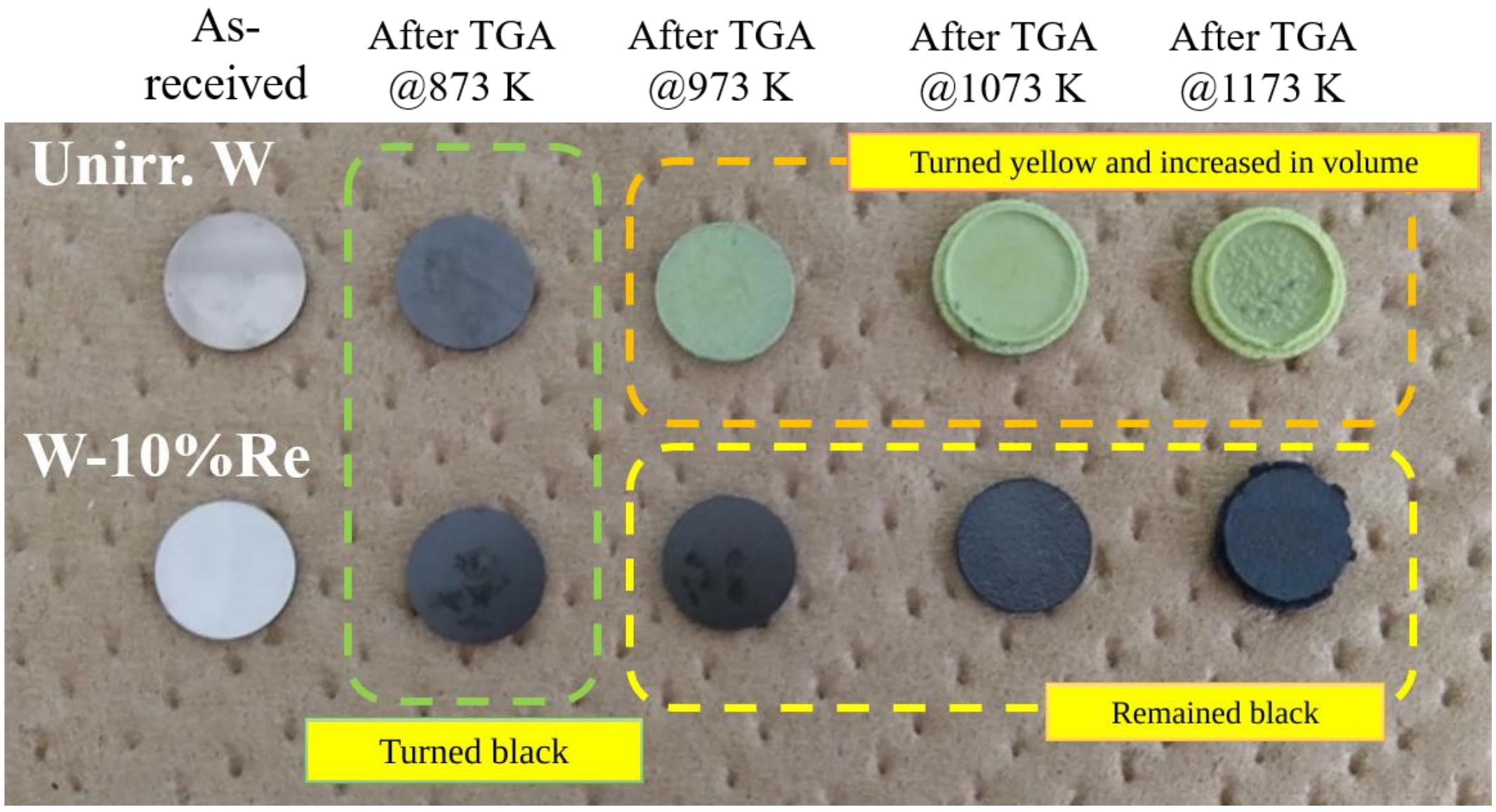

Figure 4 Surface appearance of unirradiated W and W–10%Re before/after the oxidation at each temperature.

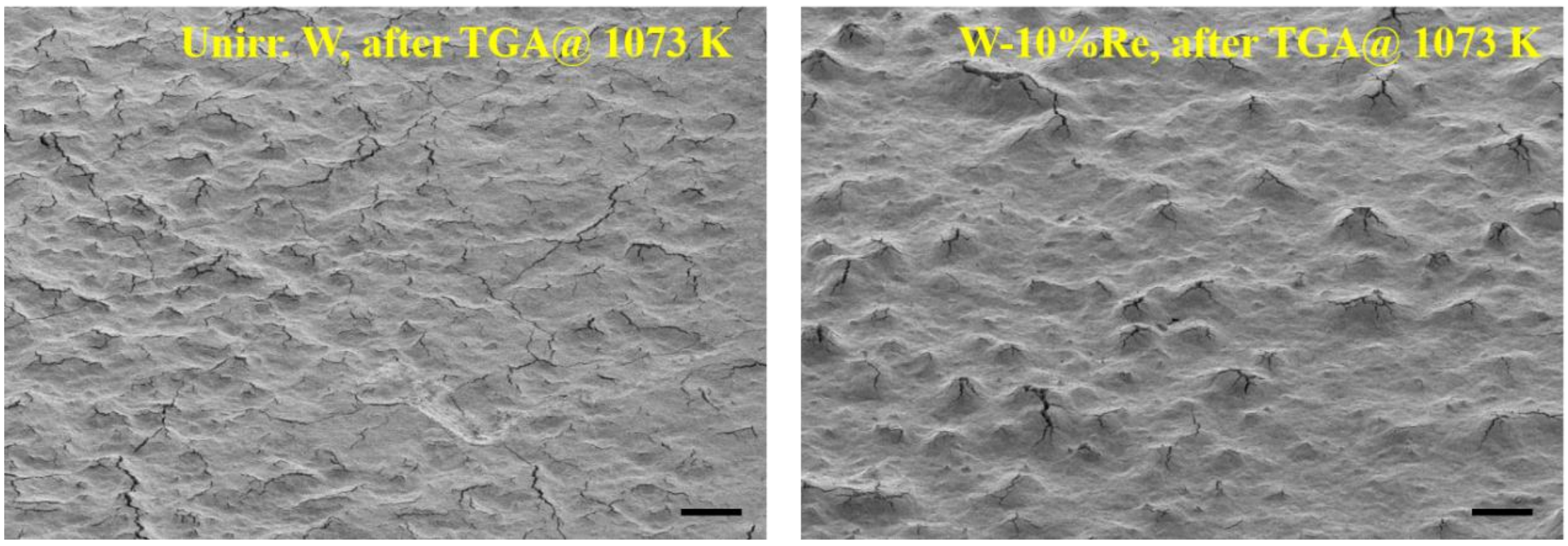

Figure 5 The surface morphology of unirradiated samples after oxidation at 1073 K. These images were taken at a tilted viewing angle. Black scale bars in each figure correspond to 100 μm.

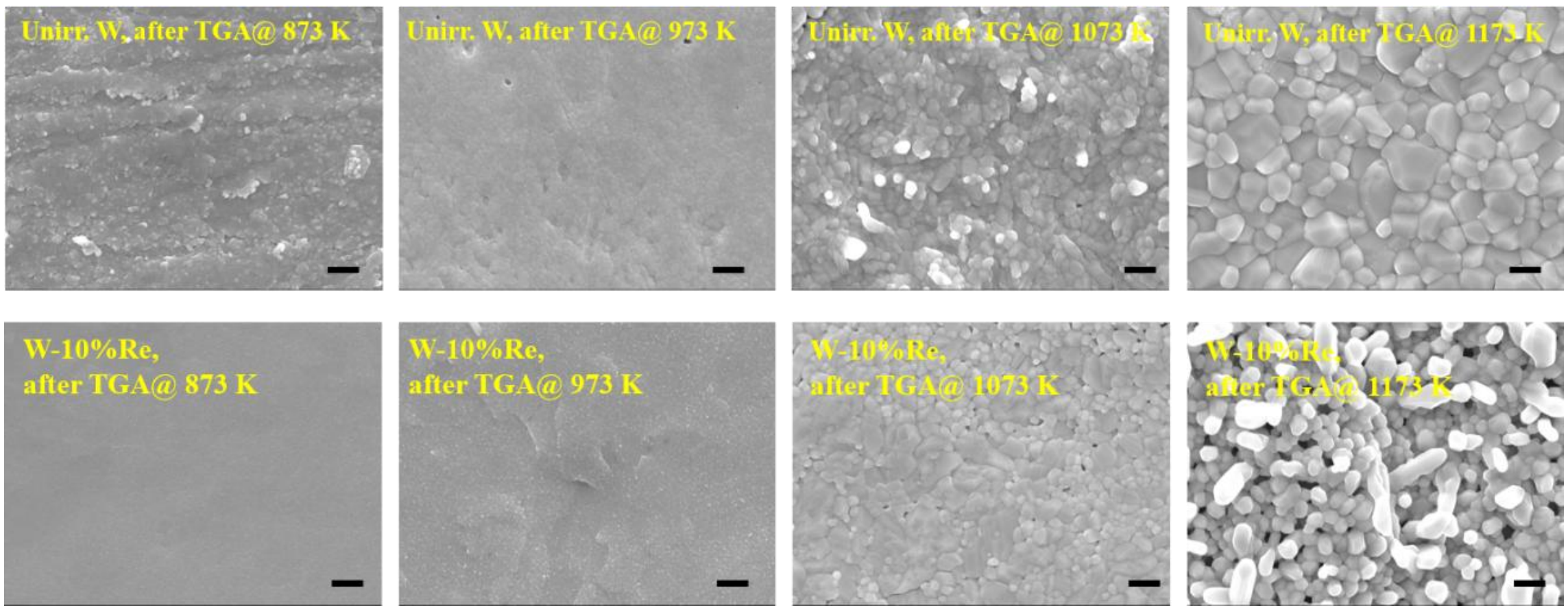

Figure 6 The morphologies of oxidized samples observed by scanning electron microscopy with a high magnification. Black scale bars in each figure correspond to 1 μm.

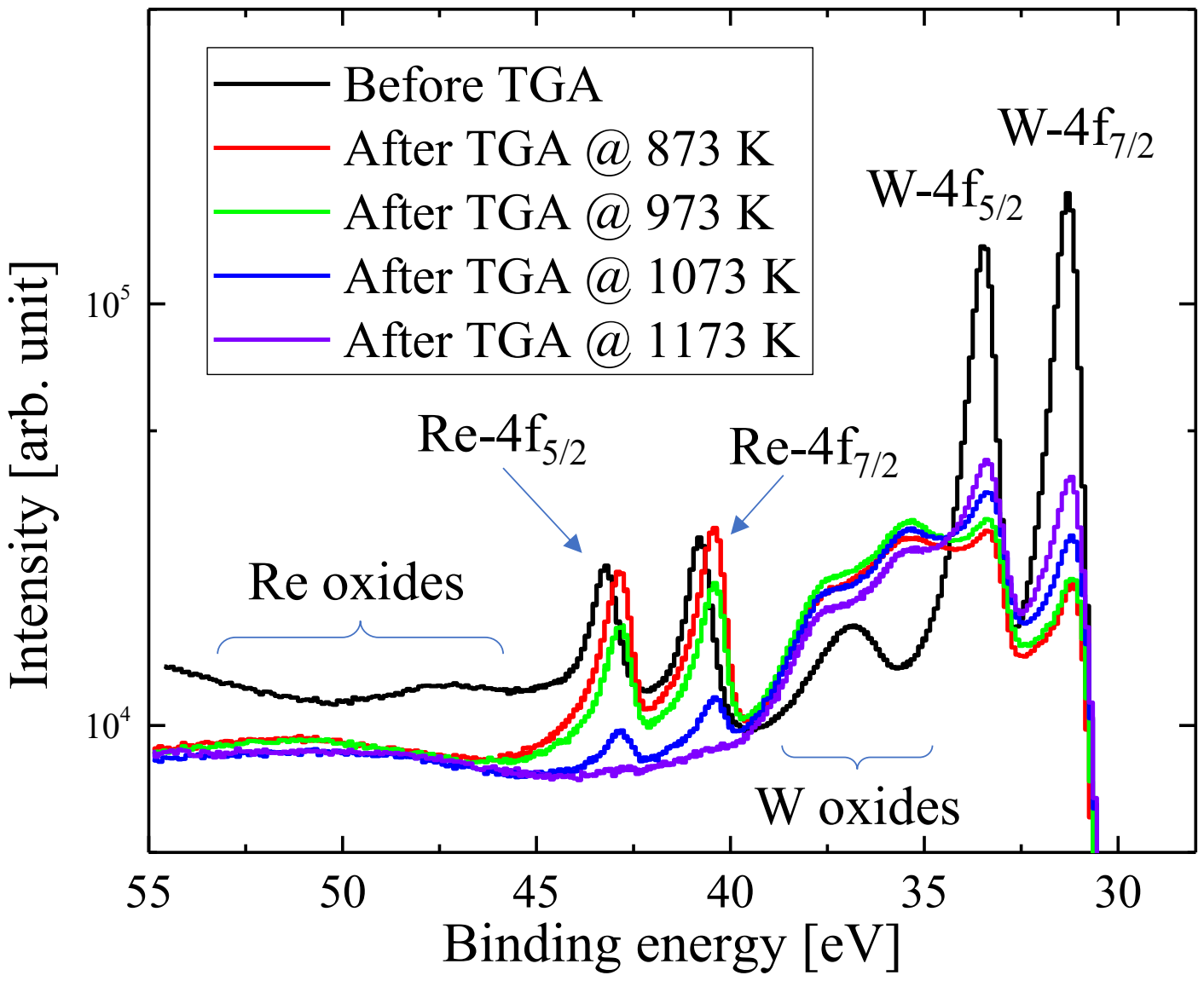

Figure 7 X-ray photoemission spectra for W 4f and Re 4f electrons for unirradiated W–10%Re before and after oxidation experiments at various temperatures. The “Re oxides” label indicates the expected binding energy range.

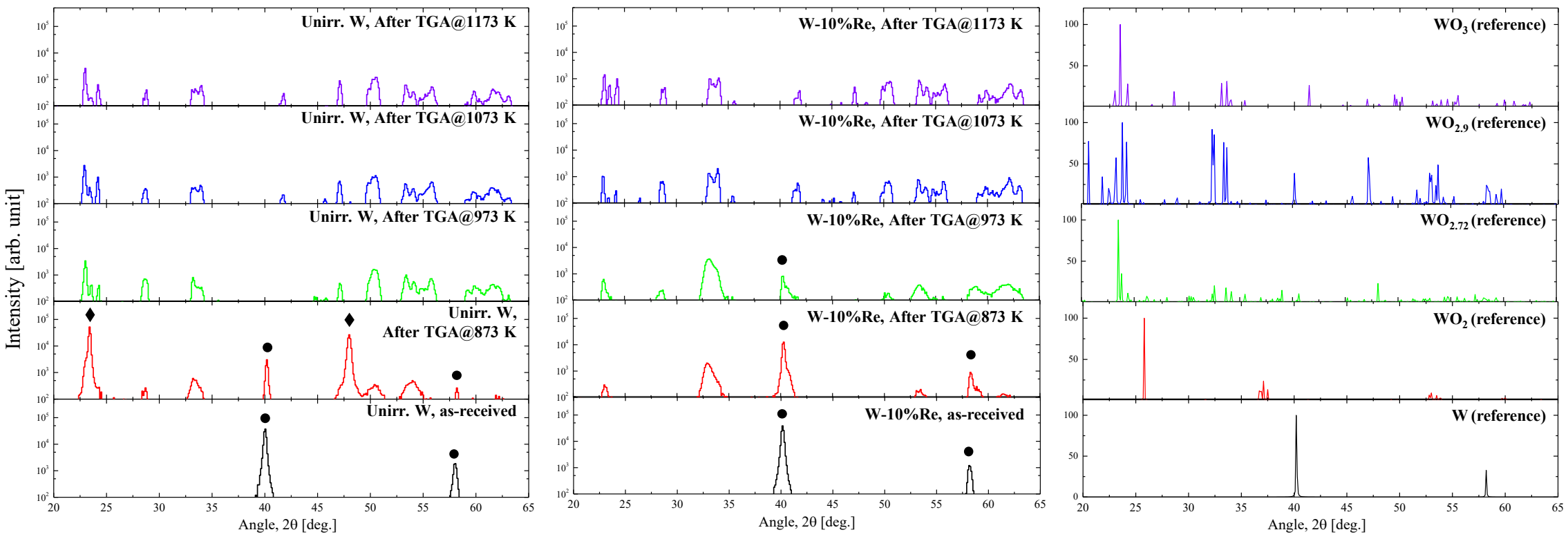

Figure 8 X-ray diffraction (XRD) patterns of unirradiated W (left column) and unirradiated W–10%Re (middle column) before and after oxidation at various temperatures, and the reference XRD patterns for various W oxide powders (right column). The black circles (●) and black diamonds (◆) denote peaks attributed to W and $WO_{2.72}$ phases, respectively. The remaining oxide peaks are consistent with both $WO_3$ and $WO_{2.9}$.